\documentclass[twocolumn,showpacs,superscriptaddress]{revtex4-2}

\usepackage{bm,graphicx,dcolumn,epstopdf,epsf,latexsym,mathbbol,dcolumn,amssymb,amsmath,color,slashed,mathrsfs,mathcomp,simplewick}

\usepackage{multirow}
\usepackage{tabularx}
\usepackage{makecell}
\usepackage{color, soul}
\usepackage{hyperref}
\usepackage{url}

\usepackage{amssymb}
\usepackage{amsmath}
\usepackage{amsfonts}
\usepackage{slashed}
\usepackage{graphicx}
\usepackage{relsize}
\usepackage{color}
\usepackage{extarrows}
\usepackage{cancel}
\usepackage{placeins}
\usepackage{float}
\usepackage{subcaption}
\usepackage{caption}
\usepackage{here}
\usepackage{enumitem} 

\begin{document}

\title{New Black Hole Solutions in Einstein-Geometric Proca Gravity with Affine Curvature-Hypercharge Mixing}

\author{Elham Ghorani}
\email{elham.ghorani@sabanciuniv.edu}
\affiliation{Faculty of Engineering and Natural Sciences, Sabancı University, 34956 Tuzla, Istanbul, T\"{u}rkiye}

\author{Beyhan Puli{\c c}e}
\email{beyhan.pulice@istinye.edu.tr}
\affiliation{Department of Basic Sciences, {\.I}stinye University, 34396, {\.I}stanbul, T\"{u}rkiye}

\author{Farruh~Atamurotov}
\email{atamurotov@yahoo.com}
\affiliation{Kimyo International University in Tashkent, Shota Rustaveli str. 156, Tashkent 100121, Uzbekistan}
\affiliation{National University of Uzbekistan, Tashkent 100174, Uzbekistan}
\affiliation{Research Center of Astrophysics and Cosmology, Khazar University, 41 Mehseti Street, Baku AZ1096, Azerbaijan}

\author{Ahmadjon Abdujabbarov}
\email{ahmadjon@astrin.uz}
\affiliation{School of Physics, Harbin Institute of Technology, Harbin 150001, People's Republic of China}
\affiliation{Institute of Fundamental and Applied Research, National Research University TIIAME, Kori Niyoziy 39, 100000 Tashkent, Uzbekistan}
\affiliation{University of Tashkent for Applied Sciences, Str. Gavhar 1, Tashkent 100149, Uzbekistan}

\begin{abstract}

In this work, we investigate static, spherically symmetric configurations in Einstein–geometric Proca gravity with affine curvature–hypercharge mixing. Building upon the metric–Palatini framework, in which a massive geometric $Z^\prime$ boson emerges from the independent affine connection, we introduce a coupling between the antisymmetric affine Ricci tensor and the Standard Model hypercharge field strength. Following electroweak symmetry breaking, this interaction induces kinetic mixing of the geometric Proca field with both the photon and the $Z$ boson. We focus on the  geometric Proca-photon sector and investigate its gravitational implications for asymptotically anti-de Sitter (AdS) black hole configurations. We derive the coupled gravitational and vector field equations and investigate the resulting configurations in AdS spacetime. We obtain analytical expressions for the geometric Proca field and show that, in the absence of an independent Maxwell charge, the electromagnetic field strength is entirely determined by the geometric Proca field in the original field basis. We then examine the associated gravitational backreaction and the dependence of the metric functions on the geometric Proca charge parameters, the mixing strength, and the effective Proca mass. The curvature singularities and horizon structure are analyzed through the Kretschmann scalar and the radial behavior of the metric functions. Our numerical analysis identifies distinct parameter-space regions associated with black hole and naked-singularity configurations and reveals how the geometric Proca parameters and kinetic mixing influence the locations of curvature singularities and horizons. These results characterize the gravitational implications of curvature-induced Proca–photon mixing within the Einstein–geometric Proca framework.

\end{abstract}

\maketitle

\section{Introduction}

General relativity (GR) provides a remarkably successful description of gravitational phenomena, from weak-field dynamics to the strong-gravity regime associated with compact astrophysical objects. Nevertheless, fundamental questions concerning the nature of dark matter and dark energy, as well as the reconciliation of gravity with quantum physics, continue to motivate investigations beyond the conventional Riemannian formulation of gravitational dynamics. Among the various extensions of GR, metric-affine and metric–Palatini theories offer a particularly interesting framework in which the spacetime metric and affine connection are treated as independent geometric variables. This generalization allows non-Riemannian geometric degrees of freedom, including those associated with nonmetricity, to participate in the gravitational dynamics \cite{Vitagliano2010,Vitagliano2011,Vitagliano2014,SotiriouLiberati2007}.

An intriguing possibility within such frameworks is the emergence of additional vector degrees of freedom directly from the affine connection. Unlike conventional vector fields introduced as independent matter components, these fields originate from the underlying geometric structure of spacetime. The connection between non-Riemannian geometry and effective Einstein–Proca dynamics has been investigated in foundational studies of metric-affine gravity, establishing the possibility of describing massive vector fields through suitable geometric extensions of the gravitational action \cite{Buchdahl1979,Obukhov1997,ObukhovVlachynsky1999,Toussaint2000}. More recently, metric–Palatini formulations incorporating quadratic invariants of the antisymmetric affine Ricci tensor have provided a dynamical realization of geometric Proca fields, including their possible implications for dark matter and interactions with ordinary matter \cite{DemirPulice2020,DemirPulice2022}. The connection between non-Riemannian geometry and effective Einstein-Proca dynamics has been investigated in metric-affine gravitational theories, demonstrating how massive vector degrees of freedom can arise from suitable curvature invariants \cite{Vitagliano2010,Obukhov1997,DemirPulice2020}.

A particularly relevant realization is Einstein-geometric Proca (EGP) gravity, in which the non-Riemannian sector of metric–Palatini gravity gives rise to a massive geometric vector field \cite{DemirPulice2020,Vitagliano2010,DemirPulice2022}. In this formulation, the vector kinetic term is generated by the quadratic antisymmetric-curvature invariant, while the Proca mass originates from the affine scalar curvature contribution. The resulting theory connects the dynamics of a massive vector boson, identified as a geometric $Z^\prime$, to the gravitational structure of spacetime. This geometric origin distinguishes the vector field from phenomenologically introduced vector fields and provides a well-defined theoretical setting for exploring its gravitational and astrophysical phenomena \cite{DemirPulice2020,DemirPulice2022}.

Black holes provide a natural arena for investigating the physical implications of additional gravitational degrees of freedom. Their horizon structure, curvature singularities, and asymptotic properties are sensitive to the field content and interactions of the underlying theory. In particular, massive vector fields can influence the gravitational field equations through both their kinetic and mass contributions, potentially modifying the spacetime geometry relative to conventional GR solutions \cite{Obukhov1997,Bekenstein1972a,Bekenstein1972b,AyonBeato2000}. The investigation of static, spherically symmetric configurations therefore provides an important step toward understanding the role of geometric Proca fields in strong-gravity environments. Related studies in metric-affine and hybrid metric–Palatini theories have also demonstrated a diverse range of compact object configurations, including black holes and wormholes, emphasizing the importance of examining both local geometric properties and global spacetime structure  \cite{Bronnikov2019,Bronnikov2020}. The existence of regular black holes with massive vector fields is subject to important restrictions under specific assumptions, as established by classical no-hair theorems and uniqueness results in Einstein–Proca and metric-affine gravity \cite{Bekenstein1972a,Bekenstein1972b,AyonBeato2000}.

The astrophysical implications of geometric Proca gravity have already been explored through several complementary approaches. Investigations of photon motion and black hole shadows have examined the influence of the geometric vector field on light propagation, including the effects of a plasma environment and constraints obtained from observations of supermassive black holes \cite{Ghorani2023}. Further studies based on quasiperiodic oscillation data have provided additional constraints on the underlying theory, extending its phenomenological applications to black hole observables \cite{Ghorani2024}. These developments establish a connection between the geometric origin of the Proca field and potentially measurable signatures of compact object spacetimes, motivating further investigations of its gravitational dynamics and interactions.

Kinetic mixing between Abelian gauge fields is a well-established mechanism \cite{Holdom1986}. Related interactions involving geometrically generated vector fields have also been investigated in non-Riemannian gravitational theories. In metric-affine effective field theories, torsion-derived vector fields can exhibit kinetic mixing with the electromagnetic field \cite{PradisiSalvio2022}, while Weyl conformal gravity provides a framework in which the geometric Weyl gauge field can mix with the Standard Model hypercharge sector \cite{Ghilencea2022,AokiLee2023,Ghilencea2025}. These developments establish a connection between non-Riemannian geometric degrees of freedom and Abelian gauge interactions, although the geometric origin of the vector fields differs among these theories.

Motivated by these developments, we extend Einstein–geometric Proca gravity by incorporating an affine curvature–hypercharge mixing interaction into the metric–Palatini action. Specifically, we consider a coupling between the antisymmetric affine Ricci tensor and the Standard Model hypercharge field strength. Following electroweak symmetry breaking, this interaction generates kinetic mixing between the geometric Proca field and the photon, together with a corresponding coupling to the $Z$ boson. In the present work, we focus on the effective geometric Proca–photon sector and investigate its implications for static, spherically symmetric asymptotically anti-de Sitter (AdS) black hole configurations.

The resulting geometric Proca–photon mixing establishes a direct relationship between the geometric vector and electromagnetic field configurations. In the absence of an independent Maxwell charge, the electromagnetic field strength is entirely determined by the geometric Proca field through their kinetic mixing in the original field basis. This feature provides a useful setting for investigating the coupled vector dynamics and their contributions to the gravitational field equations.

Asymptotically anti-de Sitter (AdS) spacetime provides a natural setting for investigating the resulting coupled vector system, where the curvature scale and the effective geometric Proca mass influence the radial behavior of the vector field and its gravitational backreaction. The interplay between the AdS curvature scale, geometric vector parameters, and Proca-photon kinetic mixing motivates a closer examination of the resulting spacetime geometry.

In the present work, we investigate static, spherically symmetric solutions in Einstein-geometric Proca gravity extended by an affine curvature-hypercharge mixing. Starting from the underlying metric–Palatini action, we obtain the effective gravitational theory incorporating Proca–photon kinetic mixing and derive the corresponding Einstein and vector field equations. We then examine the geometric Proca field in an AdS background and investigate its associated gravitational backreaction. Particular attention is devoted to the dependence of the metric functions on the geometric Proca charged $q_1$ and $q_2$, the mixing parameter $\epsilon$, and the asymptotic falloff parameter $\tilde{\sigma}$.

We further investigate the curvature and horizon properties of the resulting configurations through the Kretschmann scalar and the radial behavior of the metric functions. The parameter dependence of the singularity and horizon locations is examined numerically, together with the regions associated with different spacetime configurations. The requirement that a curvature singularity be enclosed by a regular event horizon is considered separately when discussing the physical admissibility of the configurations. In this way, the analysis aims to clarify the gravitational role of curvature-induced Proca–photon mixing within the Einstein-geometric Proca framework.

The paper is organized as follows. In Sec. II, we introduce the metric–Palatini gravitational framework with affine curvature-hypercharge mixing and derive the effective gravitational and vector field equations. In Sec. III, we investigate static, spherically symmetric solutions and examine the geometric Proca field and the associated metric functions in an asymptotically AdS background. Section IV is devoted to the curvature singularities, event horizons, and their dependence on the model parameters. Finally, Sec. V summarizes our main results and discusses their physical implications.  We use the $(-,+,+,+)$ signature for spacetime metric together with geometrical units where $G=1$ and $c=1$.

\section{\label{model} Metric-Palatini Gravity with Curvature-Hypercharge Mixing}

We consider an extended metric–Palatini gravitational framework in which the spacetime metric $g_{\mu\nu}$ and the affine connection $\Gamma^\lambda_{\mu\nu}$ are treated as independent geometric variables. In contrast to the conventional metric formulation of general relativity, the affine connection is not assumed to coincide with the Levi–Civita connection of the metric. This generalized geometric structure allows additional degrees of freedom associated with the non-Riemannian properties of spacetime to emerge dynamically.

The gravitational sector is supplemented by a quadratic invariant constructed from the antisymmetric part of the affine Ricci tensor \cite{DemirPulice2020,DemirPulice2022,Vitagliano2010}, together with a nonminimal interaction between the affine curvature and the hypercharge field strength. The resulting action is given by 
\begin{eqnarray}
&& S[g,\Gamma,\psi]=\int d^4x \sqrt{-g}\Bigg\{
\frac{M^2}{2} {R}\left(g\right) + \frac{{\overline{M}}^2}{2} {\mathbb{R}}\left(g,\Gamma\right)  \nonumber \\&& \qquad  - a {\overline{\mathbb{R}}}_{\mu\nu}\left(\Gamma\right) {\overline{\mathbb{R}}}^{\mu\nu}\left(\Gamma\right) - b {\overline{\mathbb{R}}}_{\mu\nu}\left(\Gamma\right) B^{\mu\nu} 
-V_0\Bigg\} \, ,
\label{mag-action}
\end{eqnarray}
where $M$ and $\overline M$ are mass scales characterizing the metric and affine curvature
contributions, respectively, while $a$ and $b$ are dimensionless coupling parameters.
The quantity $V_0$ represents the vacuum energy density, and $B_{\mu\nu}=\partial_\mu B_\nu-\partial_\nu B_\mu$ denotes the field strength tensor associated with the standard model (SM) hypercharge gauge field.
Furthermore, $R(g) \equiv g^{\mu\nu}{R}_{\mu\nu}\left({}^g\Gamma\right)$ is the metrical curvature scalar. The antisymmetric affine curvature is defined here by $\overline{\mathbb{R}}_{\mu\nu}(\Gamma) = \mathbb{R}_{\mu\nu}(\Gamma)-\mathbb{R}_{\nu\mu}(\Gamma)$.

The inclusion of the quadratic antisymmetric-curvature invariant is particularly significant because it provides a kinetic term for the geometric vector degree of freedom emerging from the affine connection. In addition, the curvature–hypercharge interaction establishes a direct coupling between the non-Riemannian gravitational sector and the electroweak gauge sector. Thus, the theory provides a geometric mechanism for introducing a massive vector field and its interactions without postulating an independent Proca field at the level of the original action.

To identify the additional geometric degrees of freedom, we decompose the torsion-free affine connection into its Levi–Civita component and a tensorial distortion,
\begin{eqnarray}
\label{decomp}
\Gamma^\lambda_{\mu\nu} = {}^g\Gamma^\lambda_{\mu\nu} + \Delta^\lambda_{\mu\nu} \, ,
\end{eqnarray}
in which $\Delta^\lambda_{\mu\nu}$ is a rank-(1,2) symmetric tensor field. The distortion tensor $\Delta^\lambda_{\mu\nu}$ encodes the deviation from metric compatibility and characterizes the non-Riemannian structure of spacetime. We focus on the vectorial sector of the affine geometry described by the ansatz \cite{DemirPulice2020} 
\begin{eqnarray}
\label{delta-ansatz}
\Delta^\lambda_{\mu\nu} = \frac{1}{2}\left( V_\mu \delta^\lambda_\nu + \delta^\lambda_\mu V_\nu - 3 V^\lambda g_{\mu\nu}\right)\, ,
\end{eqnarray}
where $V_\mu = \Delta^\alpha_{\alpha\mu}$ is the geometric vector field associated with the trace of the distortion tensor. Using the decomposition \eqref{decomp}, the affine Ricci tensor can be expressed in terms of the Levi-Civita Ricci tensor and the distortion tensor. Substituting the vectorial ansatz \eqref{delta-ansatz}, one obtains
\begin{equation}
\begin{aligned}
{\mathbb{R}}_{\mu\nu}(\Gamma)
={}&R_{\mu\nu}({}^{g}\Gamma)
+\frac{1}{2}\left(
{}^{g}\nabla_{\mu}V_{\nu}
-{}^{g}\nabla_{\nu}V_{\mu}
\right)\\
&-\frac{3}{2}g_{\mu\nu}\,{}^{g}\nabla_{\lambda}V^{\lambda}
-\frac{3}{2}V_{\mu}V_{\nu}.
\end{aligned}
\label{affine-Ricci}
\end{equation}
for the affine Ricci curvature, and
\begin{eqnarray}
{\overline{\mathbb{R}}}_{\mu\nu}\left(\Gamma\right) = \partial_\mu V_\nu-\partial_\nu V_\mu \, ,
\label{antisymmetric-Ricci}
\end{eqnarray}
for its anti-symmetric part.

Following electroweak symmetry breaking, the hypercharge gauge field $B_\mu$ can be expressed in terms of the photon field $A_\mu$ and the neutral weak gauge boson $Z_\mu$ through the Weinberg rotation,
\begin{align}
B_\mu=\cos\theta_W A_\mu-\sin\theta_W Z_\mu,
\end{align}
where $\theta_W$ denotes the weak mixing angle. Accordingly, the hypercharge field-strength tensor \begin{align}
B_{\mu\nu} =\cos\theta_W F_{\mu\nu} - \sin\theta_W Z_{\mu\nu},
\end{align}
where $F_{\mu \nu}=\partial_\mu A_\nu-\partial_\nu A_\mu$ and $Z_{\mu \nu}=\partial_\mu Z_\nu-\partial_\nu Z_\mu$ are the electromagnetic and neutral weak field-strength tensors, respectively.

Introducing the canonically normalized geometric vector field $Y_\mu=2\sqrt{a} V_\mu$, the curvature–hypercharge interaction gives rise to kinetic mixing between the geometric Proca field and both the photon and the $Z$ boson. Under the decompositions (\ref{affine-Ricci}) and (\ref{antisymmetric-Ricci}), the metric-Palatini action (\ref{mag-action}) reduces to \cite{Vitagliano2010,DemirPulice2020,DemirPulice2022}
\begin{eqnarray}
S[g,Y,\psi] &=& \int d^4 x \sqrt{-g} \Bigg \{\frac{R(g)}{16 \pi G_N} - \frac{1}{4} Y_{\mu \nu} Y^{\mu \nu} \nonumber \\ && - \frac{1}{2} M_Y^2 Y_{\mu} Y^{\mu} - g_Y \sin\theta_W  Y_{\mu \nu} Z^{\mu \nu} \nonumber \\ && + g_Y \cos\theta_W Y_{\mu \nu} A^{\mu \nu}-\frac{1}{4} Z_{\mu \nu} Z^{\mu \nu}  \nonumber\\
&&- \frac{1}{2} M_Z^2 Z_{\mu} Z^{\mu} - \frac{1}{4} A_{\mu \nu} A^{\mu \nu}
-V_0 \Bigg \}\, ,
\label{action-reduced}
\end{eqnarray}
defining Newton's gravitational constant $(8\pi G_N)^{-1}=M^2 + {\overline{M}}^2$, and introducing the canonical geometric vector field $Y_\mu=2 \sqrt{a} V_\mu$. The canonically normalized geometric vector field acquires the mass 
\begin{eqnarray}
M_Y^2 = \frac{3 \overline{M}^2 }{8 a} \, ,\label{Ymass}
\end{eqnarray}
which depends on the affine curvature mass scale and the coefficient of the quadratic antisymmetric-curvature invariant. This relation shows that the geometric Proca mass is not an arbitrary parameter introduced by hand, but originates from the underlying non-Riemannian geometry.

The coupling between the geometric vector and the hypercharge gauge boson is given by
\begin{eqnarray}
g_Y = - \frac{b}{2\sqrt{a}}\ \label{Y-coupling}\,. \label{Y-coupling}
\end{eqnarray}
Therefore, the effective mixing strength is determined by the parameters of the
metric-Palatini action. The presence of this interaction is an important distinction from
a minimally coupled geometric-Proca theory, since it links the geometric vector sector directly to the Standard Model gauge fields through the kinetic mixing.

In the present work, we focus on the effective gravitational and electromagnetic dynamics of the geometric vector field. To this end, we neglect the $Z$-boson and retain the photon as the relevant massless gauge degree of freedom. Under this approximation, the effective action \eqref{action-reduced} reduces to
\begin{eqnarray}
S[g,Y,\psi] &=& \int d^4 x \sqrt{-g} \Bigg \{\frac{R(g)}{2\kappa} - \frac{1}{4} Y_{\mu \nu} Y^{\mu \nu} \nonumber \\ && - \frac{1}{2} M_Y^2 Y_{\mu} Y^{\mu} + g_Y \cos\theta_W Y_{\mu \nu} F^{\mu \nu} \nonumber \\ && - \frac{1}{4} F_{\mu \nu} F^{\mu \nu}
-V_0 \Bigg \}\, ,
\label{action-model}
\end{eqnarray}
where $\kappa=8\pi G_N$, $Y_{\mu\nu}=\partial_\mu Y_\nu-\partial_\nu Y_\mu$ denotes the field-strength tensor of the geometric vector field $Y_\mu$, and $F_{\mu\nu}=\partial_\mu A_\nu-\partial_\nu A_\mu$ is the electromagnetic field strength tensor associated with the photon field $A_\mu$. \(M_Y^2\) represents the mass of the geometric vector field, while $g_Y\cos\theta_W$ characterizes its kinetic mixing with the electromagnetic sector.

The reduced theory therefore describes a massive geometric vector interacting with
the electromagnetic field through kinetic mixing, while both vector fields contribute to the gravitational dynamics through their energy-momentum tensors.

Rescaling the system with
\begin{align}
\Lambda=\kappa V_0,~ 
\hat{Y}_\mu \equiv \sqrt{\kappa} Y_{\mu},~
\hat{A}_\mu \equiv \sqrt{\kappa} A_{\mu}\, ,
\end{align}
brings the action (\ref{action-model}) to a more compact form
\begin{eqnarray}
S[g,Y,\psi] &=& \int d^4 x \sqrt{-g} \frac{1}{2\kappa}\Bigg \{R(g) - \frac{1}{2} \hat{Y}_{\mu \nu} \hat{Y}^{\mu \nu} \nonumber \\ && - M_Y^2 \hat{Y}_{\mu} \hat{Y}^{\mu} + 2g_Y \cos\theta_W \hat{Y}_{\mu \nu} \hat{F}^{\mu \nu} \nonumber \\ &&  - \frac{1}{2} \hat{F}_{\mu \nu} \hat{F}^{\mu \nu}
-2\Lambda \Bigg \} \, .
\label{action-model-rescaled}
\end{eqnarray}
The kinetic mixing is retained explicitly in the original field basis, allowing the geometric Proca and electromagnetic sectors to be described within the framework inherited from the metric-Palatini action. Although the kinetic terms can be diagonalized through a linear field redefinition, such a transformation is not necessary for deriving or solving the coupled field equations. The condition $|\epsilon|<1$ ensures a positive-definite kinetic sector, while the effective Proca mass incorporates the corresponding kinetic normalization. We therefore work in the original field basis throughout our analysis, preserving the explicit geometric Proca-photon interaction and its connection to the underlying affine curvature-hypercharge mixing.

Variation of the action (\ref{action-model-rescaled}) with respect to the metric $g_{\mu \nu}$ leads to the Einstein field equations
\begin{eqnarray}
\label{en1}
     && R_{\mu\alpha}-\frac{1}{2}Rg_{\mu\alpha}+ \Lambda g_{\mu\alpha}\nonumber \\ && 
     =  g^{\nu\beta}\hat{Y}_{\alpha\beta}\hat{Y}_{\mu\nu}-\frac{1}{4}g_{\mu\alpha}\hat{Y}_{\nu\beta}\hat{Y}^{\nu\beta}+M_{Y}^2\hat{Y}_\mu \hat{Y}_\alpha\nonumber \\ &&-\frac{M_{Y}^2}{2}g_{\mu\alpha}\hat{Y}_{\nu}\hat{Y}^{\nu}  +  g^{\nu\beta}\hat{F}_{\alpha\beta}\hat{F}_{\mu\nu}-\frac{1}{4}g_{\mu\alpha}\hat{F}_{\nu\beta}\hat{F}^{\nu\beta} \nonumber \\ && -  2g_Y\cos\theta_W \left (\hat{Y}_{\mu\rho}\hat{F}_{\alpha}{}^{\rho}
+
\hat{F}_{\mu\rho}\hat{Y}_{\alpha}{}^{\rho}
-\frac{1}{2}g_{\mu\alpha}
\hat{Y}_{\nu\beta}\hat{F}^{\nu\beta}\right ) \, .
\end{eqnarray}
The right-hand side consists of the contributions from the geometric-Proca field, the electromagnetic field, and their kinetic mixing. After contracting the Einstein field equation with the metric, we obtain
\begin{eqnarray}
R=M_Y^2\hat{Y}_{\mu}\hat{Y}^{\mu}+4\Lambda \, ,
\end{eqnarray}
putting this back into equation (\ref{en1}) leads to
\begin{eqnarray}
\label{en2}
  && 0= E_{\mu \alpha}= R_{\mu\alpha}- g^{\nu\beta}\hat{Y}_{\alpha\beta}\hat{Y}_{\mu\nu}+\frac{1}{4}g_{\mu\alpha}\hat{Y}_{\nu\beta}\hat{Y}^{\nu\beta}\nonumber \\ && -M_{Y}^2\hat{Y}_\mu \hat{Y}_\alpha - g^{\nu\beta}\hat{F}_{\alpha\beta}\hat{F}_{\mu\nu}+\frac{1}{4}g_{\mu\alpha}\hat{F}_{\nu\beta}\hat{F}^{\nu\beta} -g_{\mu\alpha}\Lambda\nonumber \\
   &&   
    +\epsilon
\left(
\hat{Y}_{\mu\rho}\hat{F}_{\alpha}{}^{\rho}
+\hat{F}_{\mu\rho}\hat{Y}_{\alpha}{}^{\rho}
-\frac{1}{2}g_{\mu\alpha}
\hat{Y}_{\nu\beta}\hat{F}^{\nu\beta}
\right)  \, ,
\end{eqnarray}
where we have introduced
\begin{eqnarray}
    \epsilon=2g_Y \cos\theta_W \, .
\end{eqnarray}
The parameter $\epsilon$ characterizes the mixing between the electromagnetic and geometric vector field strengths. Since the geometric vector originates from the independent affine connection, this parameter provides a direct connection between the curvature - hypercharge interaction and the effective vector dynamics.
Equation \eqref{en2} provides a convenient form of the gravitational field equations for the subsequent construction of black hole solutions.

Variation with respect to $\hat Y_\mu$ yields the generalized Proca equation
\begin{eqnarray}
    \label{procaeqn}
    \nabla_\mu \hat{Y}^{\mu\nu}-\epsilon  \nabla_\mu \hat{F}^{\mu\nu} - M_Y^2 \hat{Y}^\nu=0 \, .
\end{eqnarray}
The presence of the electromagnetic field strength modifies the conventional Proca equation through the kinetic mixing interaction. Consequently, the dynamics of the geometric vector cannot, in general, be considered independently of the electromagnetic sector.

Similarly, varying the action with respect to the electromagnetic potential $\hat{A}_\mu$ gives the electromagnetic field equation
\begin{eqnarray}
    \label{emeqn}
    \nabla_\mu\hat{F}^{\mu\nu}-\epsilon \nabla_\mu \hat{Y}^{\mu\nu}=0 \, .
\end{eqnarray}
This equation retains the conservation structure associated with electromagnetic gauge invariance. In the absence of external electric currents, the combination satisfies a source-free divergence equation.
Substituting the electromagnetic field equation into (\ref{procaeqn}), we eliminate the divergence of the electromagnetic field strength and obtain
\begin{eqnarray}
\label{effproca}
  \nabla_\mu\hat{Y}^{\mu\nu}-\frac{M_Y^2}{1-\epsilon^2} \hat{Y}^\nu=0 \, ,
\end{eqnarray}
This equation exhibits the dynamical effect of kinetic mixing on the massive geometric vector sector. In particular, the coefficient multiplying the vector potential can be expressed in terms of the effective mass parameter

\begin{align}
M_{eff}^2 = \frac{M_Y^2}{1-\epsilon^2} \, .
\end{align}
The distinction between the original geometric mass $M_Y$ and the effective mass $M_{\mathrm{eff}}$ is important. While $M_Y$ is determined by the affine curvature parameters of the underlying theory, $M_{\mathrm{eff}}$ also incorporates the normalization of the coupled vector kinetic sector.

The coupled Einstein, geometric Proca, and electromagnetic field equations, \eqref{en2}, \eqref{procaeqn} and \eqref{emeqn}, constitute the dynamical system underlying the black hole solutions investigated in the following section.

\section{Static, spherically symmetric Black hole solutions} 
\label{BH-solutions}
We now investigate static, spherically symmetric configurations of the Einstein-geometric Proca–Maxwell theory described by the field equations derived in Sec. II. Our main objective is to determine how the massive vector field originating from the affine connection and its kinetic mixing with the electromagnetic sector affect the gravitational field equations. 

We begin with the following static, spherically symmetric metric ansatz in space coordinates $(r,\theta, \phi)$
\begin{align}
\label{metricansatz}
g_{\mu \nu} = \text{diag}(-h(r),\frac{1}{f(r)} ,r^2, r^2 \sin ^2 \theta)\, .
\end{align}
Here, $h(r)$ and $f(r)$ are independent metric functions to be determined self-consistently from the coupled field equations. Consistent with static, spherical symmetry, we consider an electric-type configuration for the geometric Proca and electromagnetic fields
\begin{eqnarray}
\label{FeildAnsatz}
   \hat{Y}_\mu=(\hat{P}(r),0,0,0),\quad
   \hat{A}_\mu=(\hat{S}(r),0,0,0)  \, .
\end{eqnarray}
To have a dimensionless system of equations, we make the following rescaling
\begin{align}
\hat{r} := \kappa^{-1/2} r,\quad 
{\hat M}_Y^2 := \kappa M_Y^2~ \, .
\end{align}
The subtraction of the $(E_0^0)$ and $(E_1^1)$ components of the Einstein equations accordingly leads to the following equation 
\begin{align}
\label{Eins-subs}
\hat{P}^2 = \frac{1}{\hat{M}_Y^2 \hat{r}}(f h^\prime - f^\prime  h ).   
\end{align}
This equation establishes a direct connection between the geometric Proca potential and the relative behavior of the metric functions. For a nonvanishing Proca mass, the vector profile is therefore constrained by the departure from the relation $h(\hat r)=f(\hat r)$.

The $(E_2^2)$ component of the Einstein field equations reads as
\begin{align}
\label{Eins-22}
1- f -\frac{\hat{r}(h f)^\prime}{2 h} - \Lambda \hat{r}^2 -\frac{f \hat{r}^2}{2 h} (\hat{P}^{\prime 2}+\hat{S}^{\prime 2} -2 \epsilon \hat{P}^{\prime}\hat{S}^{\prime } ) = 0.
\end{align}
The final term contains the combined contributions of the geometric Proca and electromagnetic field strengths, including the kinetic mixing interaction. The term proportional to $\epsilon\hat P'\hat S'$ reflects the coupling between the radial electric-type configurations of the two vector fields. 

Eq. \eqref{Eins-subs}, together with \eqref{Eins-22}, illustrates how the geometric Proca and electromagnetic sectors influence the radial structure of the gravitational field. The cosmological constant additionally determines the asymptotic curvature of the background spacetime.

The Proca equation of motion, given in (\ref{effproca}), takes the form
\begin{eqnarray}
   && f(\hat r)\left[\left(\frac{h'(\hat r)}{h(\hat r)}-\frac{4}{\hat r}\right)\hat P'(\hat r)-2\hat P''(\hat r)\right]
   \nonumber \\ &&-f'(\hat r)\,\hat P'(\hat r)+\frac{2\hat M_Y^2}{1-\epsilon^2}\,\hat P(\hat r)=0 .
\label{effproca2}
\end{eqnarray}

In the weak field limit, we take the metric functions in the form 
\begin{align}
\label{Ads-metric}
h(\hat{r})=f(\hat{r}) = 1 + \frac{\hat{r}^2}{l^2}    , 
\end{align}
where the AdS radius $l$ is related to the negative cosmological constant through $\Lambda=-3/l^2$, in the dimensionless conventions adopted for the radial equations.

Substituting \eqref{Ads-metric} into the Proca equation \eqref{effproca2}), we obtain
\begin{eqnarray}
    \label{effproca3}\frac{\left(l^2+\hat{r}^2\right) \left(\hat{r} \hat P''(\hat{r})+2 \hat P'(\hat{r})\right)}{l^2 \hat{r}}=\frac{{\hat M}_Y^2}{1-\epsilon^2} \hat P(\hat{r}) \, .
\end{eqnarray}
The differential equation admits the following exact solution in terms of Gauss hypergeometric functions
\begin{eqnarray}
\label{hyper-sol}
\hat{P}(\hat{r}) &=& \frac{l}{\hat{r}} c_1~ _2F_1 \left( \frac{-1 - \tilde{\sigma}}{4},\frac{-1 + \tilde{\sigma}}{4},\frac{1}{2},-\frac{\hat{r}^2}{l^2}\right) \nonumber \\ && + c_2~ _2F_1 \left(\frac{1 - \tilde{\sigma}}{4},\frac{1 + \tilde{\sigma}}{4},\frac{3}{2},-\frac{\hat{r}^2}{l^2}\right) \ ,
\end{eqnarray}
where $c_1$ and $c_2$ are integration constants associated with the two linearly independent solutions. The parameter \(\tilde{\sigma}\) is defined by
\begin{align}
\label{sigma}
\tilde{\sigma}=\sqrt{1 + 4 \left(\frac{\hat{M}_Y^2}{1-\epsilon^2}\right) l^2} ~.    
\end{align}
The parameter $\tilde{\sigma}$ controls the characteristic radial behavior of the geometric Proca field and determines the corresponding asymptotic scaling exponents.

The behavior of massive vector fields in AdS spacetime is sensitive to the relation between the field mass and the background curvature scale. In particular, negative mass-squared values can be compatible with real asymptotic scaling exponents, provided the effective mass does not fall below the appropriate AdS threshold. 
For the geometric Proca field considered here, the negative-mass-squared interval is expressed as
\begin{align}
m_{BF}^2 \leq \frac{\hat{M}_Y^2}{1-\epsilon^2} < 0   ,
\end{align}
where
\begin{align}
m_{BF}^2 =  -\frac{1}{4 l^2} 
\end{align}
is the Breitenlohner-Freedman mass bound, which is required to avoid tachyonic runaway instabilities in the AdS background \cite{liu2014-thermodynamics}. 

The bound follows from requiring the parameter $\tilde{\sigma}$  in \eqref{sigma} to remain real. For $1-\epsilon^2>0$, this condition is equivalent to
\begin{align}
1+\frac{4\hat M_Y^2l^2}{1-\epsilon^2}\geq0.
\end{align}
The range of parameter $\tilde{\sigma}$ accordingly is
\begin{align}
0 \leq \tilde{\sigma} < 1 .  
\label{sigma-range}
\end{align}
The parameter $\tilde{\sigma}$ consequently provides a convenient characterization of the asymptotic solutions.

The hypergeometric solution \eqref{hyper-sol} can now be expanded in the asymptotic region $\hat{r}\rightarrow\infty$ which gives the following solution
\begin{equation}
\label{procasol}
\hat{P}(\hat{r})=\frac{q_1}{\hat{r}^{\frac{1-\tilde{\sigma}}{2}}} + \frac{q_2}{\hat{r}^{\frac{1+\tilde{\sigma}}{2}}} ~.
\end{equation}
The $q_1$ and $q_2$ terms characterize the two independent asymptotic Proca modes. In the AdS framework, these modes exhibit distinct radial falloff rates governed by $\tilde{\sigma}$. The first contribution, proportional to $q_1$, corresponds to the more slowly decaying mode, whereas the second contribution, proportional to $q_2$, decreases more rapidly for $0<\tilde{\sigma}<1$. Their relative importance depends on the radial region under consideration. The influence of the parameters $q_1$ and $q_2$ on the spacetime geometry arises through the Proca energy-momentum tensor and the associated gravitational backreaction.

The kinetic mixing also produces a corresponding contribution to the electromagnetic potential. Integrating the electromagnetic field equation, \eqref{emeqn} we get 
\begin{equation}
    \hat S(\hat r) = -\frac{c_1}{\hat r} + c_2 + \epsilon\,\hat P(\hat r)
\end{equation}
The solution contains three distinct contributions. The
constant $c_2$ is a pure gauge degree of freedom: since $\hat S$ enters the
field equations only through its field strength with zero contribuion, $c_2$ can be set to
zero without loss of generality. The constant $c_1$ is the electric charge. The last term arises from the kinetic mixing between the geometric Proca field and the electromagnetic field. In this work, we focus on solutions without an independent Maxwell charge and therefore set $c_1=0$. In this case 
\begin{equation}
    \hat S(\hat r) =\epsilon\,\hat P(\hat r)
\end{equation}
This equation holds for any $f$ and $h$, not just on the AdS background. Using the asymptotic geometric Proca profile \eqref{procasol}, we obtain the following solution for the electromagnetic field
\begin{eqnarray}
\label{emsol}
    \hat S(\hat r)=\epsilon \left(\frac{q_1}{\hat{r}^{\frac{1-\tilde{\sigma}}{2}}} + \frac{q_2}{\hat{r}^{\frac{1+\tilde{\sigma}}{2}}}\right) \, . 
\end{eqnarray} 
In this sector, the electromagnetic field is entirely determined by the geometric Proca configuration. Accordingly, the coefficients $q_1$ and $q_2$, together with the mixing parameter $\epsilon$, control the induced electromagnetic profile.

This behavior reflects the coupling between the antisymmetric affine curvature and the hypercharge field strength in the underlying metric-Palatini theory \eqref{mag-action}. Although the corresponding interaction takes the form of Abelian kinetic mixing in the effective description, the massive vector field itself originates from pure geometry. It is nevertheless important to distinguish the induced electromagnetic field from an independently charged Maxwell configuration. The absence of a homogeneous Maxwell mode means that the electromagnetic profile is not characterized by an additional independent charge parameter.

The gravitational backreaction of the vector fields is encoded in the metric functions $f(\hat r)$ and $h(\hat r)$. Motivated by the asymptotically AdS behavior and the power-law falloff of the geometric Proca field, we consider the expansions
\begin{align}
\label{metric-funcs-param}
f(\hat{r}) &= \hat{r}^2l^{-2} + 1 + \frac{n_1}{\hat{r}^{1 - \tilde{\sigma}}} + \frac{n_2}{\hat{r}}\ ,\nonumber\\
h(\hat{r}) &= \hat{r}^2l^{-2} + 1 +\frac{m_1}{\hat{r}^{1 - \tilde{\sigma}}}+\frac{m_2}{\hat{r}}\ ,
\end{align}
in which the higher inverse powers of $\hat{r}$ have been ignored. The leading term $\hat r^2l^{-2}$ represents the AdS background, while the inverse-power contributions describe deviations associated with the vector fields and gravitational integration constants.

The parameters $n_1$, $n_2$ and  $m_1$ are found in terms of $q_1, q_2$ and $m_2$ by substituting (\ref{procasol}), (\ref{emsol}), and (\ref{metric-funcs-param}) into the equations of motion
\begin{align}
\label{constants}
    n_1&=\frac{(1-\epsilon^2)(1-\tilde\sigma)}{4}\,q_1^2 , \nonumber\\
    n_2&=m_2-\frac{(1-\epsilon^2)(1-\tilde\sigma^2)}{6}\,q_1q_2 ,\nonumber\\
    m_1&=\frac{(1-\epsilon^2)(1-\tilde\sigma)}{3-\tilde\sigma}\,q_1^2 .
\end{align}
where $q_1, q_2$ and $m_2$ are free parameters. The ADM mass for this solution can be expressed as 
\begin{align}
\label{MassADM}
M_{ADM} = \frac{1}{2} \Bigg \{- m_2 + (1-\epsilon^2) q_1 q_2 \Bigg [  \gamma \tilde{\sigma} + \frac{1}{6} (1-\tilde{\sigma}) (\tilde{\sigma} + 4) \Bigg ]  \Bigg \} \, .
\end{align}
Here, $\gamma$ parametrizes the contribution associated with the surface term of the geometric Proca field. After normalizing $M_{ADM}=1$, \eqref{MassADM} gives
\begin{align}
\label{param-m2}
m_2 = (1-\epsilon^2) q_1 q_2 \Bigg [ \gamma \tilde{\sigma} + \frac{1}{6} (1-\tilde{\sigma}) (\tilde{\sigma} + 4) \Bigg ] - 2 \, .
\end{align}
This choice fixes the mass normalization and expresses $m_2$ in terms of the geometric Proca parameters and the surface term coefficient.
Setting $\gamma=1$ and substituting (\ref{constants}) and \eqref{param-m2} into the metric ansatz (\ref{metric-funcs-param}) give us the final form of the solution
\begin{align}
f(\hat r)={}&\frac{\hat r^2}{l^2}+1
+\frac{(1-\epsilon^2)(1-\tilde\sigma)\,q_1^2}{4\,\hat r^{\,1-\tilde\sigma}} \nonumber\\
&+\frac{(1-\epsilon^2)(1+\tilde\sigma)\,q_1q_2-4}{2\,\hat r}\,, \label{metric-func1}\\[6pt]
h(\hat r)={}&\frac{\hat r^2}{l^2}+1
+\frac{(1-\epsilon^2)(1-\tilde\sigma)\,q_1^2}{(3-\tilde\sigma)\,\hat r^{\,1-\tilde\sigma}} \nonumber\\
&+\frac{(1-\epsilon^2)(1+\tilde\sigma)(4-\tilde\sigma)\,q_1q_2-12}{6\,\hat r}\,. \label{metric-func2}
\end{align}
The metric functions \eqref{metric-func1} and \eqref{metric-func2} display the dependence of the gravitational geometry on the geomertic Proca charge parameters $q_1$ and $q_2$, the kinetic mixing parameter $\epsilon$, and the mass parameter $\tilde{\sigma}$.

The inverse power contributions characterize the deviation from the AdS background. In particular, the terms proportional to $q_1^2$ contain a fractional power determined by $\tilde{\sigma}$, reflecting the influence of the massive geometric vector field. The terms proportional to $q_1q_2$ encode the combined contribution of the two geometric Proca modes. Their dependence on $\epsilon$ provides a convenient way to track how the curvature-hypercharge mixing enters the metric coefficients.

For $\epsilon=0$, the curvature-hypercharge mixing is absent, the solution reduces to Einstein-geometric Proca AdS black holes studied in (\cite{Ghorani2023}, \cite{Ghorani2024}). This limit provides a direct connection with the earlier investigations of geometric Proca black holes and allows the influence of the mixing interaction to be isolated. In the massless limit, characterized by $\tilde{\sigma}=1$, the metric functions reduce to
\begin{align}
\label{massless}
f(\hat{r}) = h(\hat{r})= \hat{r}^2l^{-2} + 1 + \frac{q_1 q_2  \left(1-\epsilon ^2\right)-2}{\hat{r}},
\end{align}
In particular, setting $q_1=0$ or $q_2=0$ in \eqref{massless} recovers

\begin{align}
f(\hat r)=h(\hat r) = 1 + \frac{\hat r^2}{l^2} - \frac{2}{\hat r},
\end{align}
corresponding to the Schwarzschild-AdS form.

For the general metric functions \eqref{metric-func1} and \eqref{metric-func2}, however, the Schwarzschild–AdS limit can also be recovered by setting $q_1=0$, since all contributions associated with the geometric Proca field then vanish. By contrast, setting $q_2=0$ while retaining $q_1\neq0$ generally leaves nonvanishing contributions proportional to $q_1^2$, and the resulting geometry does not necessarily reduce to Schwarzschild–AdS. This distinction illustrates the different roles played by the two geometric Proca modes in determining the spacetime geometry.

To simplify the notation in the following analysis, we omit the hats on the dimensionless quantities and henceforth use $r$, $M_Y$, $P$, and $S$ in place of  ${\hat r}$, ${\hat M}_Y$, ${\hat P}$, and  ${\hat S}$. 

\begin{figure}[t]
    \centering
    \includegraphics[width=\columnwidth]{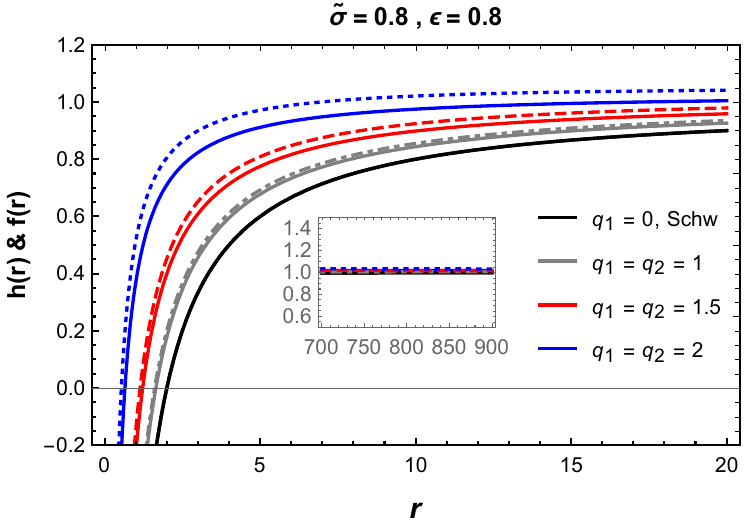}
    \caption{Metric functions $f(r)$ (solid curves) and $h(r)$ (dashed curves) for various geometric Proca charge parameters $q_1$ and $q_2$, with $\tilde{\sigma}=\epsilon=0.8$. The black curves represent the Schwarzschild reference solution $(q_1=0)$. The inset shows the large-$r$ behavior.}
    \label{metric}
\end{figure}

The radial behavior of the metric functions $f(r)$ and $h(r)$, \eqref{metric-func1} and \eqref{metric-func2}, is illustrated in Fig.~\ref{metric} for selected values of the geometric Proca parameters. The solid curves represent $f(r)$, whereas the dashed curves correspond to $h(r)$. The distinction between these functions reflects the gravitational contribution of the massive geometric vector field, whose nontrivial radial profile modifies the relation between the temporal and radial components of the metric. Consequently, the influence of the charge parameters on the metric is generally different, and their effects are also correlated with the mixing parameter $\epsilon$ and the mass parameter $\tilde{\sigma}$.

For the parameter configurations shown in Fig.~\ref{metric}, reducing the geometric Proca charges suppresses their contributions to the metric functions. In particular, the two metric functions coincide in the limiting case $q_1=0$, where the contributions associated with the geometric Proca field vanish within the present solution family. This behavior is consistent with the reduction to the Schwarzschild-AdS form discussed above.
 
To further investigate the admissible parameter space, we examine the dependence of the metric functions on the charge parameters $q_1$ and $q_2$, the kinetic mixing parameter $\epsilon$, and the mass parameter $\tilde{\sigma}$. Since these quantities enter the metric functions through different combinations, their allowed ranges are correlated rather than independent.

\begin{figure}[t]
    \centering
    \includegraphics[width=0.95\columnwidth]{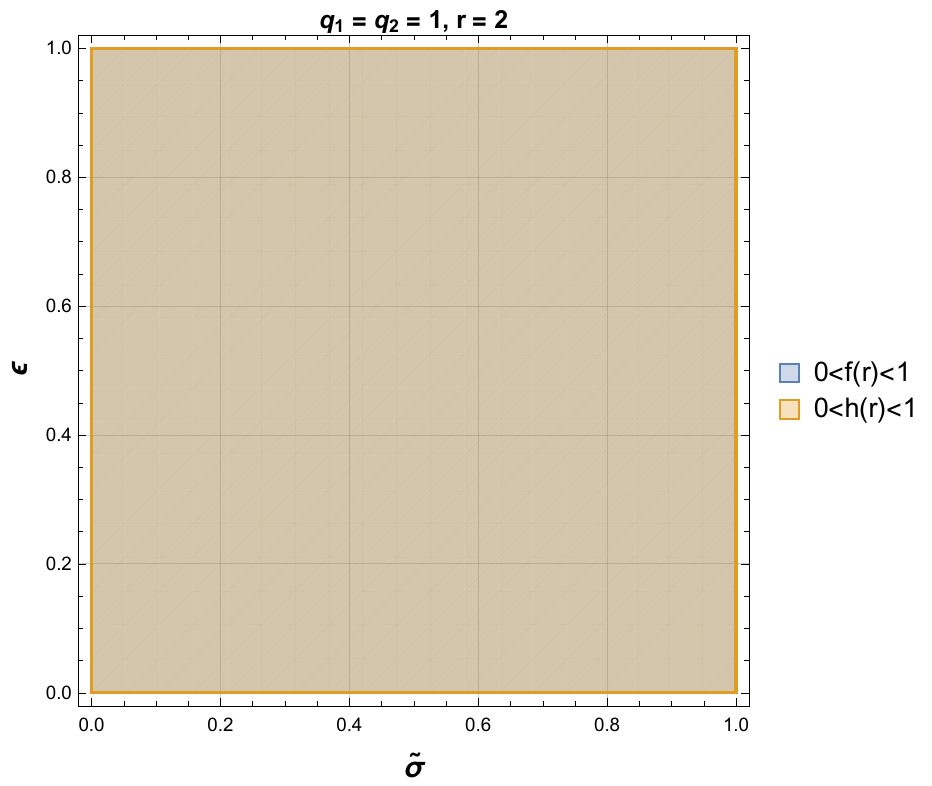}

    \vspace{0.3cm}

    \includegraphics[width=0.95\columnwidth]{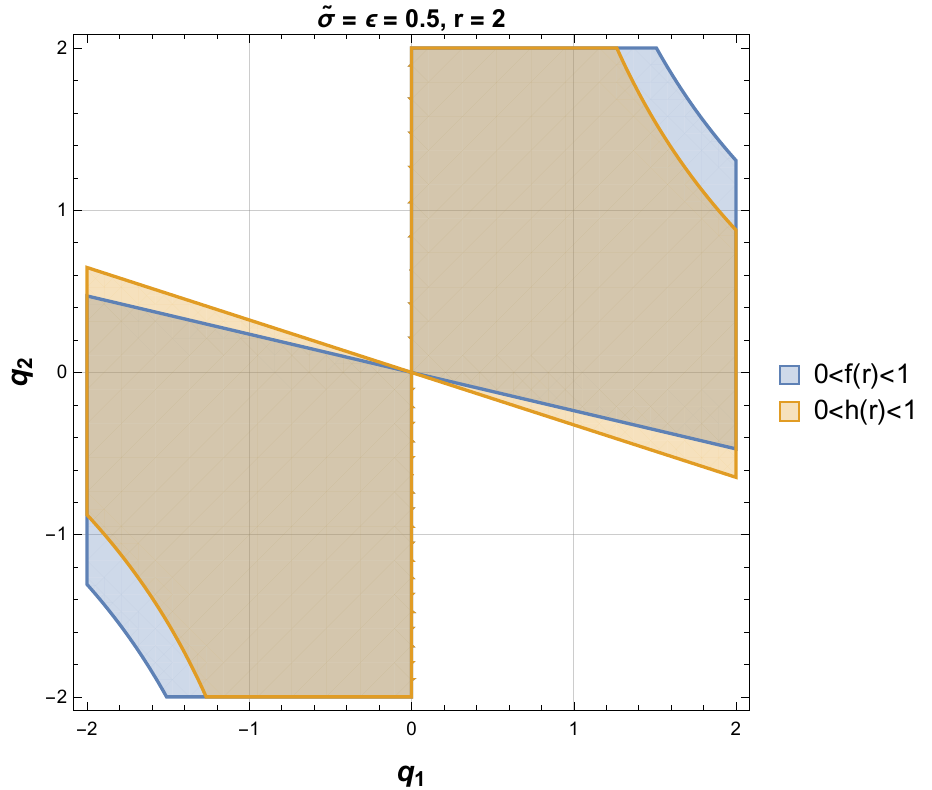}

    \caption{Allowed parameter regions satisfying $0<f(r)<1$ (blue) and $0<h(r)<1$ (orange) at $r=2$. Upper panel: $(\tilde{\sigma},\epsilon)$ parameter space for $q_1=q_2=1$. Lower panel: $(q_1,q_2)$ parameter space for $\tilde{\sigma}=\epsilon=0.5$. The overlapping regions satisfy both conditions simultaneously.}
    \label{range}
\end{figure}

Figure~\ref{range} illustrates the corresponding parameter-space regions for a representative radial position $r=2$. Following the numerical criteria adopted in the present analysis, we identify the regions satisfying $0<f(r)<1$ and $0<h(r)<1$. The blue and orange regions correspond to the individual inequalities imposed on $f(r)$ and $h(r)$, respectively, while their intersection identifies parameter combinations for which both conditions hold simultaneously.

These allowed regions depend on the chosen model parameters and therefore change when different values are considered. In our analysis, we therefore adopt parameter values from the corresponding allowed region to ensure that both metric functions satisfy the required bounds.

\section{Singularity and Horizon structure}

We now examine the singularity and horizon structure of the static, spherically symmetric spacetime configurations obtained in Sec. \ref{BH-solutions}. The geometric Proca field contributes to the gravitational dynamics through its mass and field-strength terms, while its kinetic mixing with the electromagnetic field modifies the dependence of the metric functions on the underlying vector-field parameters. These contributions may alter the radial structure of the spacetime and, consequently, the locations of candidate curvature singularities and horizons.

The central objective of this section is to investigate how the geometric Proca charge parameters $q_1$ and $q_2$, the kinetic mixing parameter $\epsilon$, and the effective mass parameter $\tilde{\sigma}$ affects the singularity structure and the horizon radius.

Throughout this section, we focus on the strong-field region
$\hat r\ll l$, where the AdS contribution $\hat r^2/l^2$ to the metric
functions is negligible compared with the remaining terms. Accordingly,
we neglect this term in the analysis of the curvature invariants, the
singularity structure, and the horizon conditions below.

To characterize the singularity structure, we consider the Kretschmann scalar (KS) $R_{\mu\nu\sigma\rho}R^{\mu\nu\sigma\rho}$, which is invariant under coordinate transformations and provides a geometric diagnostic of curvature divergences. 

For the compact parametrization of the metric functions introduced in (\ref{metric-funcs-param}), the expression obtained as follows
\begin{align}
R_{\mu\nu\sigma\rho}R^{\mu\nu\sigma\rho}
=
\frac{1}{4r^6}
\left[
\mathcal{A}+
\frac{(n_1 r^{\tilde\sigma}+n_2+r)^2}
     {(m_1 r^{\tilde\sigma}+m_2+r)^2}
\,\mathcal{B}
\right], 
\label{Kretsch-scalar}
\end{align}
with

\begin{eqnarray}
\label{Kretsch-parts}
    \mathcal{A}&=&16 \left(n_1 r^{\tilde{\sigma} }+n_2\right)^2+8 \left(n_2-n_1 (\tilde{\sigma} -1) r^{\tilde{\sigma} }\right)^2\nonumber \\ && +\frac{8 \left(m_2-m_1 (\tilde{\sigma} -1) r^{\tilde{\sigma} }\right)^2 \left(n_1 r^{\tilde{\sigma} }+n_2+r\right)^2}{\left(m_1 r^{\tilde{\sigma} }+m_2+r\right)^2}\nonumber \\ \,
    \mathcal{B}&=&\Bigg[\frac{\left(m_2-m_1 (\tilde{\sigma} -1) r^{\tilde{\sigma} }\right) \left(n_2-n_1 (\tilde{\sigma} -1) r^{\tilde{\sigma} }\right)}{n_1 r^{\tilde{\sigma} }+n_2+r}\nonumber \\ && -\frac{\left(m_2-m_1 (\tilde{\sigma} -1) r^{\tilde{\sigma} }\right)^2}{m_1 r^{\tilde{\sigma} }+m_2+r}\nonumber \\ && +2 m_1 \left(\tilde{\sigma} ^2-3 \tilde{\sigma} +2\right) r^{\tilde{\sigma} }+4 m_2\Bigg]^2 \, .
\end{eqnarray}
The radial dependence of the curvature invariant is governed by the coefficients $n_1,n_2,m_1,m_2$, which encode the contributions of the geometric Proca field and its mixing with the electromagnetic field. The occurrence of these coefficients in both the numerator and denominator introduces a nontrivial dependence of the curvature behavior on the model parameters.

Besides $r=0$, the denominators in \eqref{Kretsch-scalar} and \eqref{Kretsch-parts} suggest additional candidate locations at which the curvature invariant may become divergent. In particular, one such condition is
\begin{equation}
m_1 r^{\tilde{\sigma}} + m_2 + r = 0,
\label{SecSingularity}
\end{equation}
which is equivalent to $h(r)=0$. Substituting $m_1$ and $m_2$ in (\ref{SecSingularity}) we get
\begin{align}
\label{singularity-eq}
    &\frac{1}{6}\,q_1q_2(1-\epsilon^2)(1+\tilde\sigma)(4-\tilde\sigma)\,
    \nonumber\\
   &+\frac{q_1^2\,(1-\epsilon^2)(1-\tilde\sigma)r^{\tilde\sigma}}{3-\tilde\sigma}\,+r-2=0 .
\end{align}
Eq. \eqref{singularity-eq}  makes explicit the dependence of the candidate singular radius on the asymptotic Proca amplitudes, the mixing strength, and the effective mass parameter. In particular, the contributions proportional to $q_1^2$ and $q_1q_2$ enter with different parameter combinations, indicating that the location of the candidate singularity is sensitive to the relative values and signs of the Proca charge parameters. 

\begin{figure}[t]
    \centering
    \includegraphics[width=0.95\columnwidth]{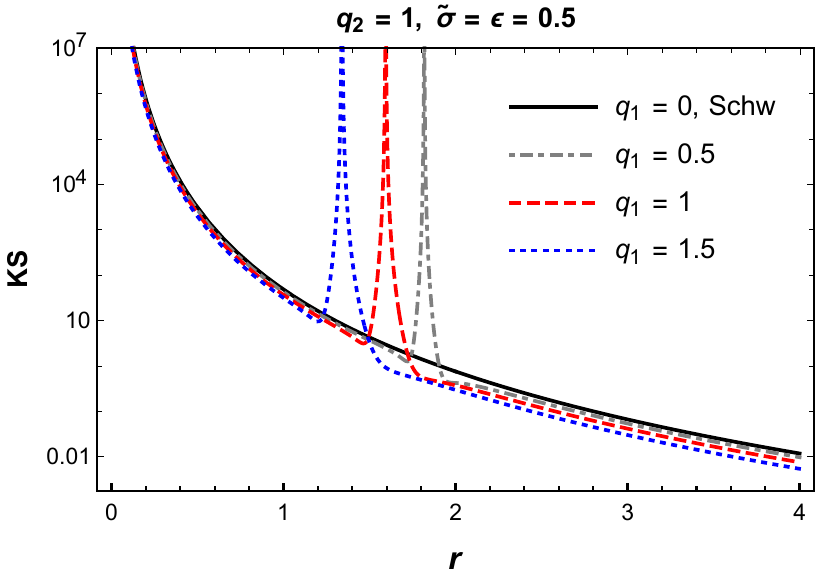}
    \includegraphics[width=0.95\columnwidth]{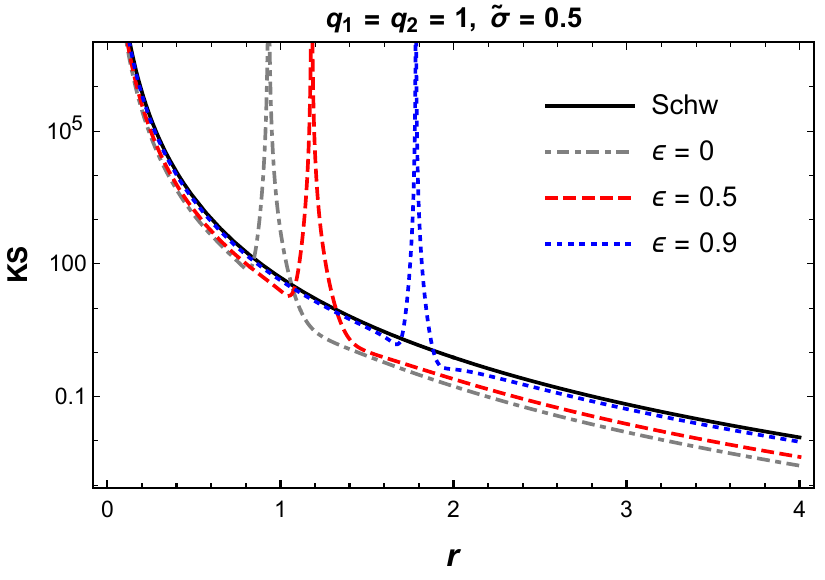}
    \caption{Kretschmann scalar (KS) as a function of the radial coordinate $r$ for different values of the geometric Proca charge parameter $q_1$ (upper panel) and kinetic mixing parameter $\epsilon$ (lower panel). The KS exhibits a central singularity at $r=0$ and a parameter-dependent divergence at $r=r_{\mathrm{sing}}$.}
    \label{KS}
\end{figure}

The radial behavior of the KS is illustrated in Fig. \ref{KS} for representative values of the model parameters. The two panels are designed to isolate the influence of $q_1$ and $\epsilon$.

In the upper panel, $q_2=1$ and $\tilde{\sigma}=\epsilon=0.5$ are held fixed while $q_1$ is varied. The Schwarzschild reference curve, corresponding to $q_1=0$, exhibits the familiar central curvature divergence at $r=0$. For the nonzero values of $q_1$ shown, the curves additionally develop pronounced divergences at parameter dependent positive radial positions. The locations of these additional divergences shift as $q_1$ changes. Within the displayed parameter range, increasing $q_1$ moves the apparent divergence toward smaller radial distances. This behavior indicates that the geometric Proca contribution can substantially modify the radial curvature profile relative to the Schwarzschild reference geometry.

The lower panel illustrates the dependence on kinetic mixing for $q_1=q_2=1$ and $\tilde{\sigma}=0.5$. The curves corresponding to $\epsilon=0$, $0.5$, and $0.9$ exhibit distinct divergence locations. For the parameter values shown, increasing $\epsilon$ shifts the singularities to larger radii. These results demonstrate that the geometric Proca charge parameters and the kinetic mixing parameter effect the radial structure of the curvature invariant in the chosen parametrization.

We next investigate whether the candidate curvature singularities can be enclosed by an event horizon.

A true black hole solution requires an event horizon that encloses the singularity, which we obtain from the real roots of $f(r)=0$. We define
\[
r_{\mathrm{sing}} \equiv \{ r \in \mathbb{R} \,:\, h(r)=0 \}, 
\qquad
r_{\mathrm{H}} \equiv \{ r \in \mathbb{R} \,:\, f(r)=0 \}.
\]
Having a black hole solution requires that
\begin{equation}
\label{rsing}
r_{\mathrm{sing}} < r_{\mathrm{H}}.
\end{equation}  

\begin{figure*}[h]
    \centering
    \includegraphics[scale=0.55]{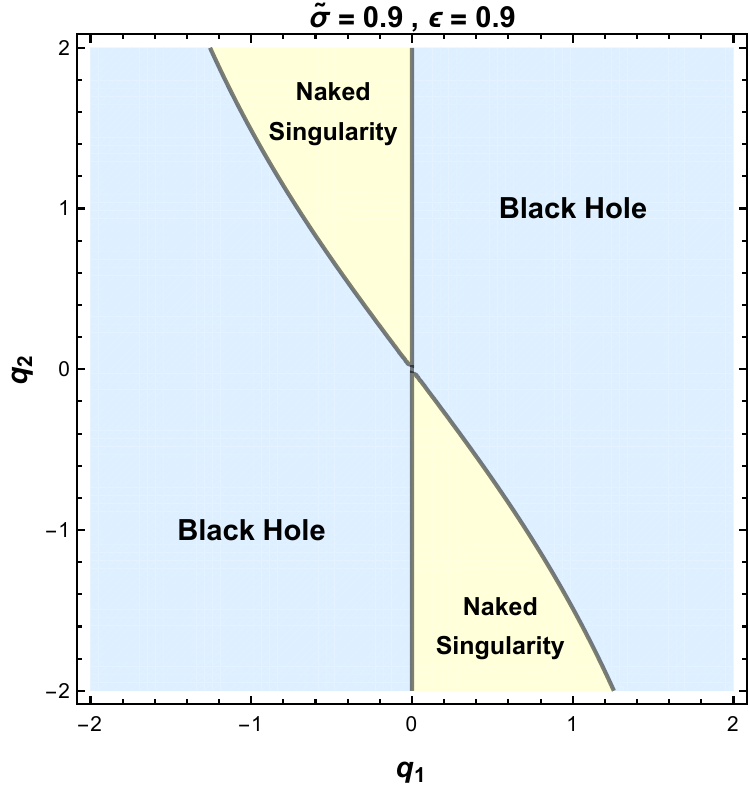}
    \includegraphics[scale=0.55]{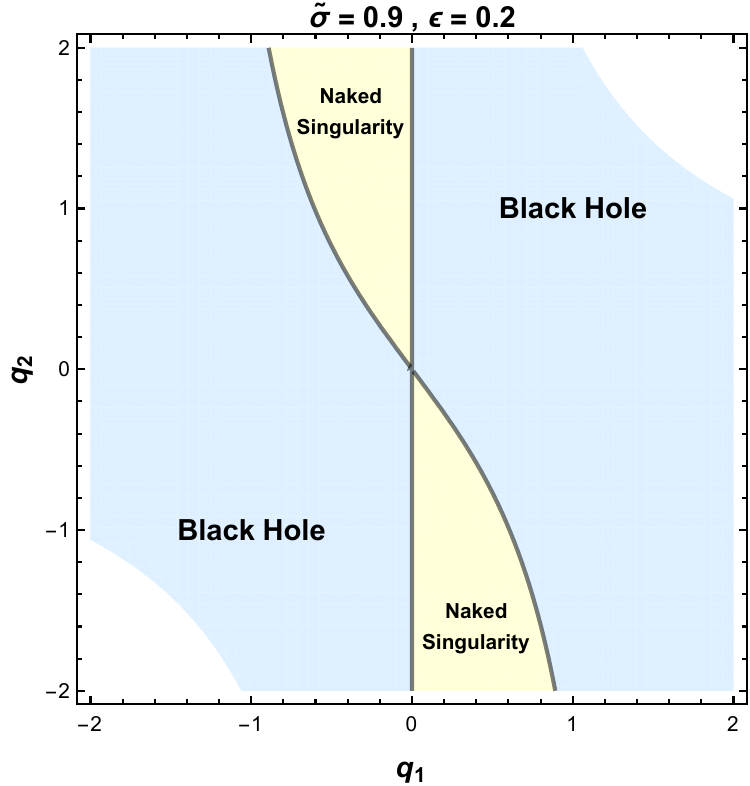}
    \includegraphics[scale=0.55]{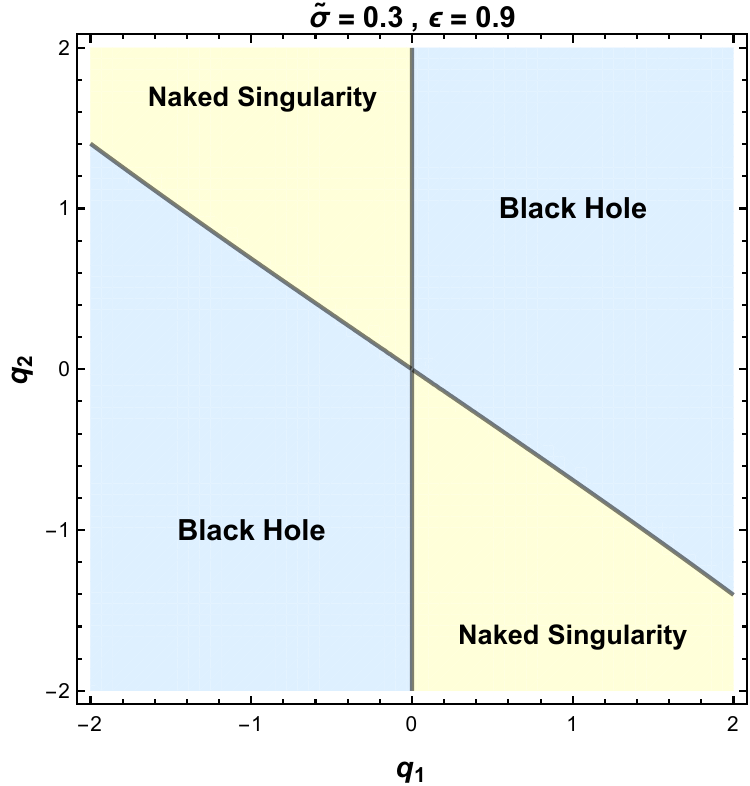}
    \includegraphics[scale=0.55]{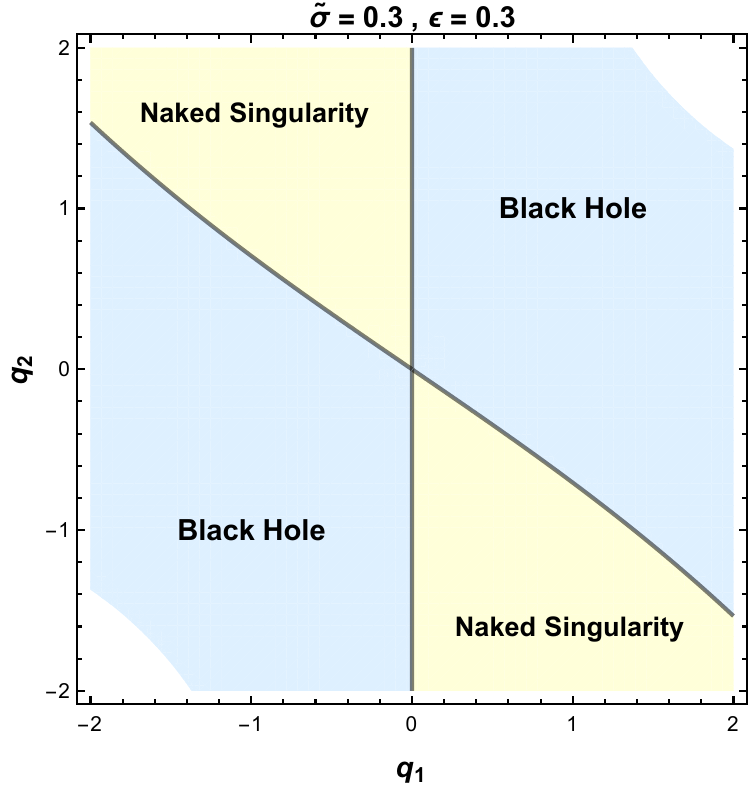}
    \caption{Parameter space regions in the $(q_1,q_2)$ plane for different values of $\tilde{\sigma}$ and $\epsilon$. The blue and yellow regions correspond to configurations labeled as black holes and naked singularities, respectively.}
    \label{BHPossibility}
\end{figure*}

Fig.~\ref{BHPossibility} shows the regions in the $(q_1,q_2)$ plane where the curvature singularity is enclosed by the event horizon, $r_{\mathrm{sing}}<r_H$ (blue), and those where it is not, $r_{\mathrm{sing}}>r_H$ (yellow), for different values of $\tilde{\sigma}$ and $\epsilon$. From (\ref{singularity-eq}) and the horizon condition $f(r)=0$  (\ref{eq-horizon}), several general features follow. First, since the Proca charges enter only through the combinations $q_1^2$ and $q_1q_2$, both $r_{\mathrm{sing}}$ and $r_H$ are invariant under $(q_1,q_2)\rightarrow(-q_1,-q_2)$, and each panel is therefore symmetric under reflection through the origin.

Second, the two boundaries that separate the colored regions have different physical meanings. The vertical line $q_1=0$ corresponds to the Schwarzschild limit. Although both conditions then reduce to $r-2=0$, the root of $h(r)$ no longer represents a curvature singularity, since the Kretschmann scalar reduces to its Schwarzschild form and diverges only at $r=0$, Fig.~\ref{KS}. This line therefore marks the disappearance of the additional singularity rather than a configuration in which the singularity lies on the horizon. Close to this line, the dominant correction comes from the $q_1q_2$ term, whose sign reverses across $q_1=0$, so the singularity moves from inside to outside the horizon. The curved boundary in the opposite-sign quadrants, by contrast, is a genuine critical curve: along it, $q_1\neq0$ and $r_{\mathrm{sing}}=r_H$, so the curvature singularity lies exactly on the horizon.

When $q_1$ and $q_2$ have the same sign, the singularity is hidden behind the horizon throughout the displayed range. When they have opposite signs, the outcome depends on the relative magnitudes of the two charges: a naked singularity arises when $|q_2|$ is sufficiently large compared with $|q_1|$, whereas a black hole is obtained for smaller $|q_2|$.

The parameters $\epsilon$ and $\tilde{\sigma}$ determine the position of this critical curve. At fixed $\tilde{\sigma}$ (compare the two panels in each row), ... decreasing $\epsilon$ shifts the outer part of the boundary curve toward
the $q_2$ axis and confines the naked-singularity region to a narrower wedge. Weaker kinetic mixing therefore enlarges the black hole region in the opposite-sign sector. At fixed $\epsilon=0.9$ (left column), decreasing $\tilde{\sigma}$ from $0.9$ to $0.3$ flattens the boundary and enlarges the naked-singularity region, indicating that larger values of $\tilde{\sigma}$ favor horizon formation. For smaller values of $\epsilon$ (right column), white regions also appear at large same-sign charges. In these regions, neither $h(r)=0$ nor $f(r)=0$ admits a positive real root, so the solution has no horizon, and the central singularity at $r=0$ is not covered.

Within the explored parameter range, the relative signs of the Proca charges are thus the primary factor determining whether the singularity is hidden, while $\epsilon$ and $\tilde{\sigma}$ control the extent of the black hole region.

\begin{figure*}[h]
    \centering
    \includegraphics[width=0.4\linewidth]{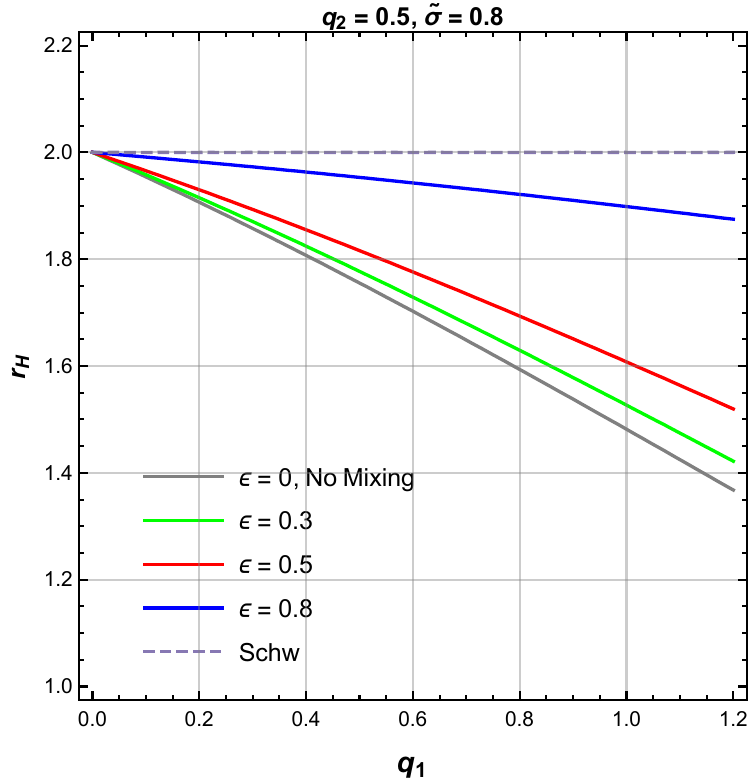}
    \includegraphics[width=0.4\linewidth]{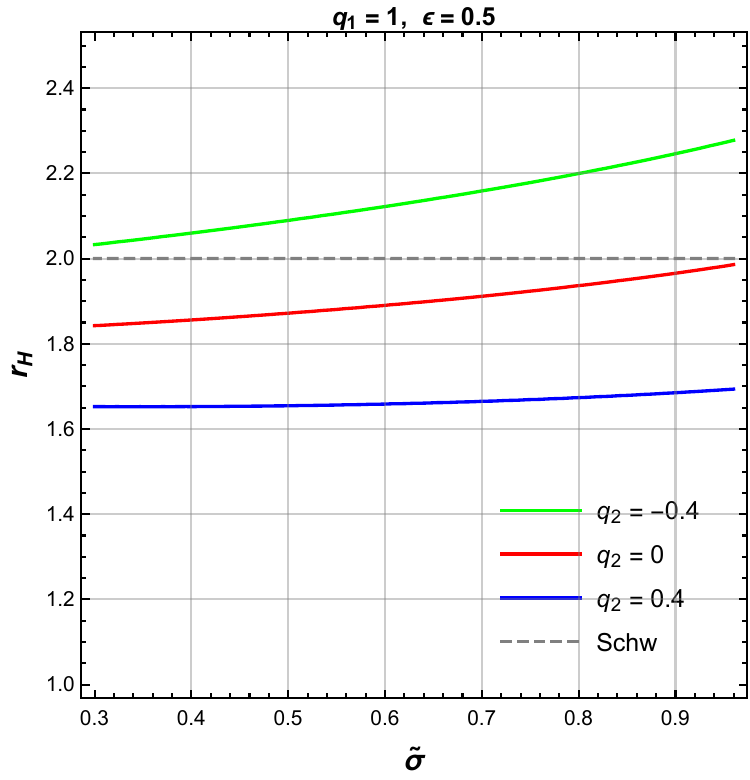}
    \includegraphics[width=0.4\linewidth]{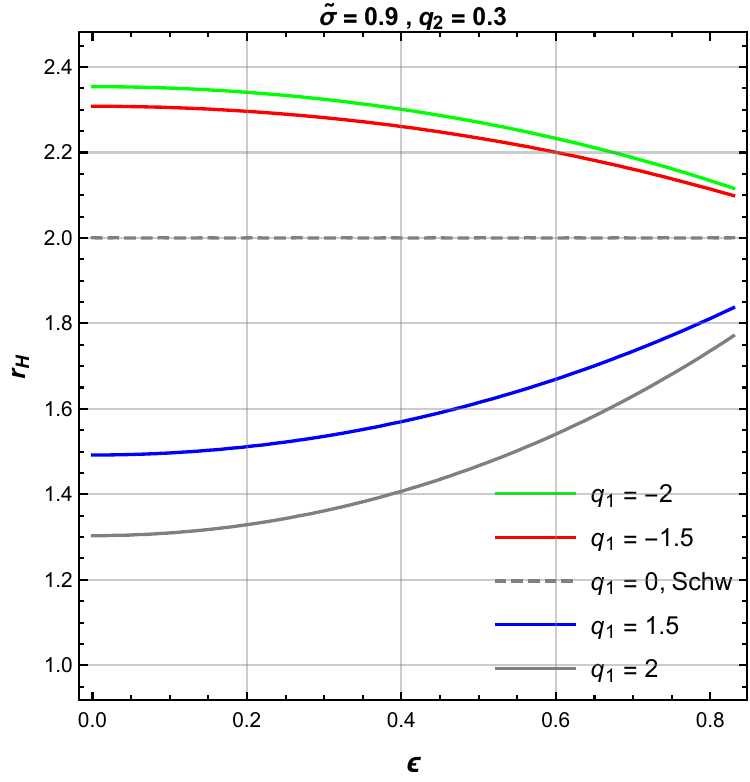}
    \includegraphics[width=0.4\linewidth]{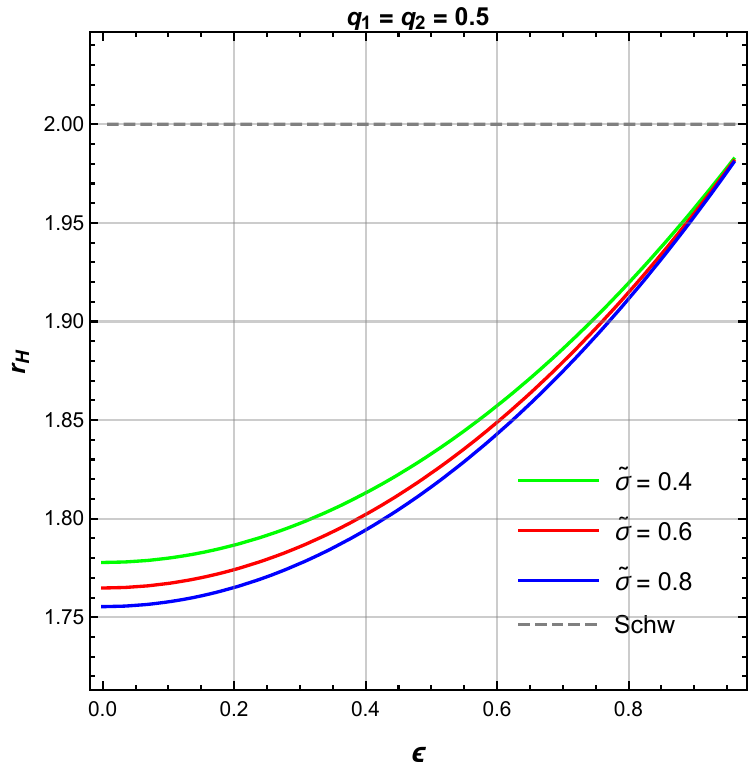}
\caption{Dependence of the event-horizon radius $r_H$ on $q_1$ (upper left), $\tilde{\sigma}$ (upper right), and the kinetic mixing parameter $\epsilon$ (lower panels) for different values of the geometric Proca parameters $q_1$, $q_2$, and $\tilde{\sigma}$. The dashed horizontal lines indicate the Schwarzschild reference value $r_H=2$.}
    \label{horizon}
\end{figure*}

We now investigate how the event horizon behaves as a function of the model parameters. The equation $f(r_H)=0$ gives us 
\begin{align}
\label{eq-horizon}
    &\frac{1}{2}\,q_1q_2\,(1-\epsilon^2)(1+\tilde\sigma)
     \nonumber\\
    &+\frac{1}{4}q_1^2\,(1-\epsilon^2)(1-\tilde\sigma)\,r_H^{\tilde\sigma}+r_H-2=0 .
\end{align}
In the limit $q_1=0$, the equation reduces to $r_{H}-2=0$, recovering the Schwarzschild horizon radius, $r_{H}=2$.
The dependence of $r_H$ on the model parameters is illustrated in Fig. \ref{horizon} . The four panels separately examine the effects of $q_1$, $q_2$, $\tilde{\sigma}$, and $\epsilon$, providing a systematic comparison of the corresponding radial behavior.

In the upper-left panel, the parameter $q_2=0.5$ and $\tilde{\sigma}=0.8$ are fixed, while $q_1$ is varied for different mixing strengths. The horizon radius decreases with increasing $q_1$ over the displayed interval. The decrease is more pronounced for smaller values of $\epsilon$, whereas larger mixing strengths yield a comparatively weaker reduction. All curves approach the Schwarzschild reference value $r_H=2$ as $q_1\rightarrow0$, consistently with the reduction of \eqref{eq-horizon} in this limit.

The upper-right panel shows the dependence on $\tilde{\sigma}$ for $q_1=1$, $\epsilon=0.5$, and different values of $q_2$. In the plotted parameter range, the candidate horizon radius increases with $\tilde{\sigma}$. The curves are vertically separated according to $q_2$, demonstrating that the charge parameter $q_2$ significantly affects the radial root. In particular, the negative value of $q_2$ shown produces a larger horizon radius than the corresponding zero and positive values. This behavior is consistent with the dependence of the metric on the product $q_1 q_2$, whose contribution changes sign when the sign of $q_2$ is reversed.

The lower-left panel examines the dependence of $r_H$ on the kinetic mixing parameter for $\tilde{\sigma}=0.9$ and $q_2=0.3$, with several values of $q_1$. For negative $q_1$, the horizon radius decreases as $\epsilon$ increases, whereas for positive $q_1$, it exhibits an increasing behavior. This results demonstrate that the influence of kinetic mixing depends sensitively on the geometric charge.

Finally, the lower-right panel presents the dependence on $\epsilon$ for $q_1=q_2=0.5$ and different values of $\tilde{\sigma}$. In this case, the horizon radius increases with the kinetic mixing parameter throughout the plotted range. The separation between the curves further indicates that the Proca mass parameter, $\tilde{\sigma}$, modifies the quantitative response of the horizon radius to kinetic mixing.

Taken together, the numerical results demonstrate that the horizon radius depends nontrivially on the geometric Proca charges, the kinetic mixing parameter, and the mass parameter. These parameters collectively influence the spacetime geometry through the energy–momentum contributions of the vector fields. Their effects on the horizon radius are therefore best understood as correlated modifications rather than independent, universally monotonic deformations. In particular, the nontrivial Proca sector allows the metric functions $h(r)$ and $f(r)$ to differ, while the Schwarzschild–AdS form is recovered in the appropriate limiting configurations. The asymptotic behavior further illustrates how the geometric Proca  contribute to deviations from the underlying AdS geometry.

\section{Conclusion}

In this work, we have studied static, spherically symmetric black hole solutions in Einstein–geometric Proca gravity incorporating affine curvature-hypercharge mixing. Starting from a metric–Palatini gravity framework, in which the spacetime metric and affine connection are treated as independent geometric variables, we have considered the Einstein-geometric Proca gravity with Maxwell field describing a massive vector field of geometric origin kinetically coupled to the electromagnetic sector. Within this framework, the Proca mass emerges from the non-Riemannian curvature contribution, whereas the mixing interaction originates from the coupling between the antisymmetric affine Ricci tensor and the Standard Model hypercharge field strength.

We have derived the coupled Einstein, geometric Proca, and electromagnetic field equations and examined their implications for static, spherically symmetric configurations in an asymptotically anti-de Sitter (AdS) spacetime. The kinetic mixing modifies the effective Proca mass through the factor $1-\epsilon^2$, thereby influencing the radial behavior of the massive vector field. By considering the Proca equation on a fixed AdS background, we have obtained an analytical solution in terms of hypergeometric functions and identified two independent charge parameters $q_1$ and $q_2$. Their radial falloff is governed by the parameter $\tilde{\sigma}$, which depends on the geometric Proca mass, the AdS curvature scale, and the kinetic mixing strength.

The electromagnetic sector exhibits an induced contribution arising from its kinetic coupling to the geometric Proca field. In particular, when the independent homogeneous Maxwell contribution is set to zero, the electromagnetic potential is determined by the geometric Proca configuration. This establishes a direct relationship between the geometric vector and the electromagnetic field.

To investigate the gravitational response, we have considered asymptotically AdS metric functions characterized by the geometric Proca amplitudes $q_1$ and $q_2$, the mixing parameter $\epsilon$, and the effective mass parameter $\tilde{\sigma}$. The resulting expressions exhibit distinct radial corrections to the temporal and radial metric components, reflecting the contributions of the massive geometric vector field.

We have investigated the behavior of the metric functions $h(r)$ and $f(r)$, as illustrated in Fig.~\ref{metric}, and examined relevant limiting cases, including the Schwarzschild limit. Furthermore, we have determined the admissible parameter space, in Fig.~\ref{range}, by imposing the bounds $0<f(r)<1$ and $0<h(r)<1$, thereby identifying the allowed parameter ranges that ensure the physical consistency of the solutions.

We have subsequently examined the curvature singularities and horizon structures through the Kretschmann scalar and the radial roots of the metric functions. The numerical results displayed in Fig.\ref{KS} indicate that, in addition to the central curvature divergence, certain parameter configurations develop an additional divergence at a finite radial position. The location of this second singularity depends on the geometric charges and the kinetic mixing strength. In the representative configurations considered, increasing $q_1$ shifts the second singularity toward smaller radial distances, whereas increasing $\epsilon$ moves it toward larger radii.

The parameter space analysis presented in Fig. \ref{BHPossibility} further reveals a nontrivial dependence of the candidate black hole and naked-singularity regions on $q_1$, $q_2$, $\epsilon$, and $\tilde{\sigma}$. In particular, the relative signs of the two asymptotic Proca amplitudes play an important role in determining the structure of these regions. The contributions proportional to $q_1^2$ and $q_1q_2$ influence the geometry differently, with the latter changing sign under the reversal of either amplitude. The boundaries separating the different parameter space regions are also modified by the kinetic mixing and effective mass parameters.

Our parameter-space analysis further reveals that the singularity and horizon structures depend sensitively on the relative signs and magnitudes of the geometric Proca charges $q_1$ and $q_2$. The configurations exhibit a reflection symmetry under $(q_1,q_2)\rightarrow(-q_1,-q_2)$, reflecting the dependence of the metric functions on $q_1^2$ and $q_1q_2$. Within the explored parameter range, same-sign Proca charges favor configurations in which the singularity remains hidden behind the event horizon, whereas opposite-sign charges may lead to naked singularities, depending on their relative magnitudes. The kinetic mixing parameter $\epsilon$ and the mass parameter $\tilde{\sigma}$ further control the boundaries between these regions. In particular, weaker kinetic mixing enlarges the black hole region in the opposite-sign sector, while larger values of $\tilde{\sigma}$ favor horizon formation. These results demonstrate the interplay between the geometric Proca parameters and kinetic mixing in determining the singularity and horizon structures of the resulting spacetime configurations.

We have also studied the dependence of the horizon radius $r_H$ on the model parameters. As illustrated in Fig.\ref{horizon}, the radial root exhibits different trends depending on the chosen values of the geometric charges, kinetic mixing strength, and effective mass parameter. For the representative configurations considered, increasing $q_1$ can reduce the horizon radius, whereas its dependence on $\epsilon$ and $\tilde{\sigma}$ is sensitive to the remaining parameters. These results demonstrate the correlated influence of the geometric vector configuration and curvature-hypercharge mixing on the radial structure of the spacetime.

Overall, the present study provides an analytical and numerical characterization of static, spherically symmetric configurations in Einstein-geometric Proca gravity with affine curvature-hypercharge mixing. Our results highlight the interplay between non-Riemannian geometric degrees of freedom, massive vector dynamics, and the spacetime structure of asymptotically AdS black holes. In particular, they demonstrate how the geometric Proca parameters and kinetic mixing influence the metric functions, curvature singularities, and horizon structure, providing a framework for exploring the gravitational implications of geometric Proca-photon interactions.

Several directions remain open for future investigation. The optical properties of these configurations, including photon trajectories, black hole shadows, and gravitational lensing, could provide further insights into their observational signatures. Another important extension concerns black hole thermodynamics, particularly temperature, entropy, and thermodynamic stability. The dynamics of spinning test particles may also reveal additional features of the underlying spacetime geometry. Finally, investigating the quasinormal mode spectrum would provide further insights into the dynamical properties and perturbative stability of these black hole configurations.

\acknowledgments
B. P. would like to acknowledge networking support by the COST Actions CA23115 - Relativistic Quantum Information (RQI) and CA23130 - Bridging high and low energies in search of quantum gravity (BridgeQG) funded by COST (European Cooperation in Science and Technology). B. P. is supported in part by the TÜBİTAK 2515-COST grant 125F332, associated with COST Action CA23115 - RQI.

\bibliographystyle{apsrev4-2}  

\bibliography{references}

\end{document}